\documentclass[aps,prd,twocolumn,nolongbibliography,superscriptaddress,nofootinbib]{revtex4-2}

\usepackage{amsmath,amssymb,booktabs,graphicx,hyperref,xcolor}
\hypersetup{colorlinks,linkcolor=blue!50!black,urlcolor=blue!50!black,citecolor=blue!50!black}

\newcommand{\beq}{\begin{equation}}
\newcommand{\eeq}{\end{equation}}
\newcommand{\Gc}{\Gamma_{\rm cusp}}
\newcommand{\cE}{\mathcal{E}}
\newcommand{\K}{\mathbb{K}}
\newcommand{\bA}{\boldsymbol{A}}
\newcommand{\bF}{\boldsymbol{F}}

\begin{document}

\title{Exact BDS constants in planar $\mathcal N=4$ super-Yang--Mills theory}
\author{Benjamin Basso}
\affiliation{Laboratoire de Physique de l'\'Ecole Normale Sup\'erieure, ENS, Universit\'e PSL, CNRS, Sorbonne Universit\'e, Universit\'e Paris Cit\'e, F-75005 Paris, France}
\date{\today}

\begin{abstract}
The logarithm of a planar MHV amplitude in $\mathcal N=4$ super-Yang--Mills theory contains, next to the remainder function, a constant that does not depend on the number of scattered particles. This constant stems from the BDS ansatz and is expected to be scheme independent. We propose that it equals five times the logarithm of the cosmic normalization of the six-gluon amplitude, which is expressed in terms of the Fredholm determinant of the BES kernel. A related formula, involving also the octagon determinant, is proposed for the BDS constant of MHV form factors of the stress tensor. Both formulas reproduce all available perturbative data, as well as the leading strong-coupling behavior of amplitudes and form factors, which relies on the O(6) sigma model. Combined with the four-loop Sudakov form factor, they determine the finite parts of the four- and five-gluon amplitudes at this order, the former in agreement with an unpublished computation.
\end{abstract}
\maketitle

\section{Introduction}
Scattering amplitudes in planar $\mathcal N=4$ super-Yang--Mills (SYM) theory are remarkably simple~\cite{Dixon:2011xs,Travaglini:2022uwo,DelDuca:2022skz}. For few particles and maximally helicity violating (MHV) configurations, they are captured by the Bern--Dixon--Smirnov (BDS) ansatz~\cite{Bern:2005iz,Anastasiou:2003kj}, which parametrizes them in terms of a handful of functions of the coupling $g^2=\lambda/(4\pi)^2$. Denoting by $\mathcal A_n$ the $n$-gluon amplitude divided by its tree-level value, the ansatz reads
\beq
\ln\mathcal A_n\stackrel{\rm BDS}{=}\sum_{L\ge1}g^{2L}f^{(L)}(\epsilon)\,\mathcal A_n^{(1)}(L\epsilon)+C_A+O(\epsilon)\,,
\label{eq:BDS}
\eeq
where $\mathcal A_n^{(1)}$ is the one-loop amplitude in $D=4-2\epsilon$ dimensions,
\beq
\mathcal A_n^{(1)}(\epsilon)=-\frac{1}{\epsilon^2}\sum_{i=1}^n\Big(\frac{\mu^2}{-s_{i,i+1}}\Big)^{\epsilon}+F^{(1)}_{A,n}+O(\epsilon)\,,
\label{eq:A1poles}
\eeq
with $s_{i,i+1}=(p_i+p_{i+1})^2$ the Mandelstam invariants, $\mu$ the dimensional-regularization scale, and $F^{(1)}_{A,n}$ a known finite function of the kinematics~\cite{Bern:2005iz,Bern:1994zx}. The coupling dependence of~\eqref{eq:BDS} enters through the coefficients $f_k^{(L)}$,
\beq
f^{(L)}(\epsilon)=f_0^{(L)}+\epsilon f_1^{(L)}+\epsilon^2f_2^{(L)}\,,
\label{eq:fL}
\eeq
which dress the infrared poles in~\eqref{eq:A1poles}, and through an $n$-independent constant \mbox{$C_A=\sum_{L\ge2}g^{2L}C_A^{(L)}$}, referred to here as the BDS constant.

The ansatz is expected to be exact for $n=4,5$. For $n\ge6$, the right-hand side of~\eqref{eq:BDS} receives an extra finite term, known as the remainder function~$R_{A,n}$, which came to light through the duality between MHV amplitudes and null polygonal Wilson loops~\cite{Alday:2007hr,Drummond:2007aua,Brandhuber:2007yx,Drummond:2007cf,Drummond:2007au}. It behaves simply in the soft and collinear limits, where $R_{A,n}\to R_{A,n-1}$, with $R_{A,4}=R_{A,5}=0$ by definition.

The remainder function has been the subject of intensive study in recent years. Unlike the BDS ansatz, its kinematic dependence is not known in general, but it is heavily constrained. Dual conformal symmetry restricts it to a function of dual conformal cross ratios~\cite{Drummond:2007au}, while the Steinmann relations~\cite{Caron-Huot:2016owq,Drummond:2017ssj,Caron-Huot:2019bsq,He:2021mme,Caron-Huot:2020bkp} and the Wilson loop operator product expansion (OPE)~\cite{Alday:2010ku} severely limit its analytic structure. These constraints enabled its construction to high loop orders, notably for $n=6$, through powerful bootstrap methods~\cite{Caron-Huot:2020bkp} (see also \cite{Dixon:2023kop,He:2025tyv,He:2026xhz,Cao:2026wyb,Cao:2026eef} for recent developments), and even at finite coupling in the OPE regime, using integrability~\cite{Basso:2013vsa}.

By contrast, much less progress has been made on the BDS part itself. Its leading infrared coefficients $f_0^{(L)}$ are given by the cusp anomalous dimension,
\beq
\Gc=4\sum_{L\ge1}g^{2L}f_0^{(L)}=4g^2-8\zeta_2g^4+88\zeta_4g^6+\dots\,,
\label{eq:Gcusp}
\eeq
which is known to all loops from integrability, through the Beisert--Eden--Staudacher (BES) equation~\cite{Beisert:2006ez}. The subleading coefficients in~\eqref{eq:fL} and the BDS constant $C_A$ have however only been computed through low loop orders~\cite{Anastasiou:2003kj,Bern:2005iz,Guan:2023gsz,Dixon:2017nat,Agarwal:2021zft,Lee:2021lkc} and resisted an exact treatment. One reason is that these coefficients depend on the regularization scheme. For instance, even within dimensional regularization, an $\epsilon$-dependent redefinition of the coupling preserves the form~\eqref{eq:BDS} but shifts $f_1^{(L)}$ and $f_2^{(L)}$. They also differ for the Higgs regulator~\cite{Alday:2009zm,Henn:2010bk,Henn:2010ir} or the dual Wilson loop~\cite{Drummond:2007cf}, although all share the same $\Gc$ and remainder function.

The BDS constant is an exception in this respect, as it is expected to be scheme independent~\cite{Henn:2011by}. Any regularization in which divergences factorize wedge by wedge, i.e.\ into contributions from pairs of adjacent legs as in~\eqref{eq:A1poles} (see also Appendix~\ref{app:ffunc}), should differ from~\eqref{eq:BDS} only by such wedge contributions, which cannot affect the $n$-independent constant $C_A$. This can be checked explicitly at two loops for several regulators~\cite{Henn:2011by,Henn:2010ir}. Scheme independence also allows a meaningful comparison with string theory at strong coupling, where yet another regularization is used.

Like $\Gc$ and the remainder function, $C_A$ is thus a natural target for integrability. The pentagon OPE~\cite{Basso:2013vsa} cannot compute $C_A$ directly, since it deals with infrared-finite ratios, in which the constant cancels together with the divergences. It nonetheless points toward a key ingredient, namely the Fredholm determinant of the BES kernel, which, as conjectured in~\cite{Basso:2020xts}, also determines the cosmic normalization factor $\rho$ of the six-gluon amplitude~\cite{Caron-Huot:2019vjl,Caron-Huot:2019bsq,Dixon:2023kop,Dixon:2026sjg}. In this paper, we propose that $C_A=5\ln\rho$ at any coupling, and provide evidence for it through comparison with known (low-$n$) results at weak and strong coupling.

Similar considerations apply to MHV form factors of the stress tensor, which obey the decomposition~\cite{Brandhuber:2012vm}
\beq
\ln\mathcal F_n=\sum_{L\ge1}g^{2L}f^{(L)}(\epsilon)\,\mathcal F_n^{(1)}(L\epsilon)+C_F+R_{F,n}+O(\epsilon)\,,
\label{eq:BDSF}
\eeq
with the same universal coefficients $f_k^{(L)}$ and one-loop poles as in~\eqref{eq:A1poles}, but with their own finite part $F^{(1)}_{F,n}$, remainder function~$R_{F,n}$ and scheme-independent BDS constant $C_F$. We conjecture an analogous exact expression for the latter, involving the octagon kernel, a tilted version of the BES kernel~\cite{Basso:2020xts,Bajnok:2024bqr} that plays an important role in the form factor OPE~\cite{Sever:2020jjx,Sever:2021xga,Basso:2023bwv} and in numerous other quantities~\cite{Belitsky:2019fan,Belitsky:2022itf,Basso:2024hlx,Georgoudis:2026flq}.

\section{Conjectures}
We propose that
\begin{align}
C_A&=5D_{\pi/4}-\frac52\zeta_2\Gc\,,\label{eq:conjA}\\
C_F&=2D_{\pi/4}-\frac12D_0-\frac12\zeta_2\Gc\,.\label{eq:conjF}
\end{align}
Here $D_\alpha$ is the logarithm of the Fredholm determinant of the tilted BES kernel at angle $\alpha$, and $\zeta_n=\zeta(n)$, with $\zeta$ the Riemann zeta function. Only the cusp ($\alpha=\pi/4$) and octagon ($\alpha=0$) angles enter.

The BES kernel~\cite{Beisert:2006ez} is defined, for any $g$, by
\beq
\K_{ij}=2j(-1)^{j(i+1)}\int_0^\infty\frac{dt}{t}\,\frac{J_i(2gt)J_j(2gt)}{e^t-1},\quad i,j\ge1\,,
\label{eq:Kij}
\eeq
where $J_i$ is the Bessel function of the first kind. Its tilted version $\K(\alpha)$~\cite{Basso:2020xts} rescales the blocks with indices $i,j$ of equal parity by $2\cos^2\alpha$ and the others by $\sin(2\alpha)$, so that $\K(\pi/4)=\K$. Then
\beq
D_\alpha=\ln\det[1+\K(\alpha)]\,,\quad\Gamma_\alpha=4g^2\big[(1+\K(\alpha))^{-1}\big]_{11}\,,
\eeq
with $\Gamma_{\pi/4}=\Gc$. Unlike $D_{\pi/4}$, the octagon determinant is known in closed form~\cite{Belitsky:2019fan,Basso:2020xts},
\beq
D_0=D_{\rm oct}=\frac14\ln{\left[\frac{\sinh(4\pi g)}{4\pi g}\right]}\,.
\label{eq:Doct}
\eeq
As anticipated, the conjecture~\eqref{eq:conjA} can be written as
\beq
C_A=5\ln\rho\,,\qquad \ln\rho=D_{\pi/4}-\frac{\zeta_2}{2}\Gc\,,
\label{eq:CArho}
\eeq
where the expression for $\ln\rho$ is that of~\cite{Basso:2020xts}.

\begin{table*}[t]
\centering
\renewcommand{\arraystretch}{1.4}
\begin{tabular}{c|l|l}
\toprule
$L$ & $C_A^{(L)}$ & $C_F^{(L)}$\\
\midrule
2 & $-5\zeta_4$ & $4\zeta_4$\\
3 & $\tfrac{250}{3}\zeta_6+40\zeta_3^2$ & $-\tfrac{181}{3}\zeta_6+16\zeta_3^2$\\
4 & $-\tfrac{2415}{2}\zeta_8-800\zeta_3\zeta_5$ & $835\zeta_8-16\zeta_2\zeta_3^2-320\zeta_3\zeta_5$\\
5 & $17200\zeta_{10}-160\zeta_4\zeta_3^2+8400\zeta_3\zeta_7+4560\zeta_5^2$ & $-\tfrac{57644}{5}\zeta_{10}+96\zeta_4\zeta_3^2+320\zeta_2\zeta_3\zeta_5+3360\zeta_3\zeta_7+1824\zeta_5^2$\\
\bottomrule
\end{tabular}
\caption{Coefficients of $g^{2L}$ in the conjectures~\eqref{eq:conjA} and~\eqref{eq:conjF}. The entries for $L\le3$ agree with the available data~\eqref{eq:2loop}, \eqref{eq:FF3} and~\eqref{eq:CA3}, with $C_A^{(1)}=C_F^{(1)}=0$. The remaining entries are predictions.}
\label{tab:weak}
\end{table*}

\section{Weak coupling checks}
Expanding our conjectures at weak coupling is straightforward. It amounts to expanding the Bessel functions in~\eqref{eq:Kij}, using $\K_{ij}=O(g^{i+j})$ and
\beq
\int_0^\infty\frac{dt}{t}\frac{t^N}{e^t-1}=(N-1)!\,\zeta(N)\,.
\eeq
The results through five loops are listed in Table~\ref{tab:weak} (see Appendix~\ref{app:higher} for six and seven loops). They can be compared with perturbation theory through three loops.

Since the constants do not depend on $n$, they can be extracted from low-$n$ data. The simplest cases to consider are the $n=4,5$ amplitudes and the $n=2$ (Sudakov) form factor, where the remainder functions vanish. The sole complication is that the BDS constants mix with $-nf_2^{(L)}/L^2$ produced by the infrared divergences in~\eqref{eq:BDS}. For example, subtracting $\sum_{L\ge1}g^{2L}\big(f_0^{(L)}+\epsilon f_1^{(L)}\big)\mathcal A_n^{(1)}(L\epsilon)$ from $\ln\mathcal A_n$ leaves
\beq
c_n=C_A-n\sum_{L\ge2}g^{2L}\,\frac{f_2^{(L)}}{L^2}\,,\qquad n=4,5\,.
\label{eq:c4}
\eeq
Similarly, the Sudakov form factor $\mathcal F_2(q^2)$, with ${q^2=s_{12}}$, gives access to the constant $S$ (denoted $L^{\rm fin}(\epsilon=0)$ in~\cite{Lee:2021lkc}),
\beq
S = \ln\mathcal F_2(-\mu^2)\big|_{\epsilon^0} = C_F+\frac{\zeta_2}{4}\Gc-2\sum_{L\ge2}g^{2L}\,\frac{f_2^{(L)}}{L^2}\,,
\label{eq:Sud}
\eeq
where the $\zeta_2$-term comes from $F^{(1)}_{F,2}=\zeta_2$. Combinations of observables are thus needed to eliminate $f_2^{(L)}$.

Through two loops, all these quantities are known explicitly~\cite{Bern:2005iz,Anastasiou:2003kj,Brandhuber:2012vm}, with $C_{A}^{(1)} = f_{2}^{(1)} = C_{F}^{(1)} = 0$ by definition, and\footnote{Due to a different normalization of the coupling, $M^{(1)}_n$ of~\cite{Bern:2005iz} is half our $\mathcal A^{(1)}_n$, $f^{(L)}=2^{L-1}f^{(L)}_{\rm BDS}$ and $C_A^{(L)}=2^LC^{(L)}_{\rm BDS}$.}
\beq
C_A^{(2)}=-5\zeta_4\,,\quad f_2^{(2)}=-2\zeta_4\,,\quad C_F^{(2)}=4\zeta_4\,.
\label{eq:2loop}
\eeq
At three loops, separating $f_2^{(3)}$ from $C_F^{(3)}$ requires two observables. The Sudakov form factor~\cite{Gehrmann:2011xn} gives one combination~\eqref{eq:Sud}. The $n=3$ form factor gives another, once its remainder function~\cite{Dixon:2020bbt} is subtracted. A high-precision evaluation of the latter yielded~\cite{Guan:2023gsz,Chen:2023hmk}
\beq
f_2^{(3)}=124\zeta_3^2+\frac{1909}{12}\zeta_6\,,\quad C_F^{(3)}=-\frac{181}{3}\zeta_6+16\zeta_3^2\,.
\label{eq:FF3}
\eeq
To our knowledge, the corresponding amplitude constant $C_A^{(3)}$ has not been reported analytically, although it is accessible from the known four-gluon amplitude. The latter gives~\cite{Bern:2005iz}
\beq
c_4^{(3)}=\frac{341}{27}\zeta_6-\frac{136}{9}\zeta_3^2\,,
\label{eq:ab}
\eeq
from which it follows, using $f_2^{(3)}$ and~\eqref{eq:c4}, that
\beq
C_A^{(3)}=\frac{250}{3}\zeta_6+40\zeta_3^2\,.
\label{eq:CA3}
\eeq
The numerical evaluation of the five-gluon amplitude~\cite{Spradlin:2008uu} offers an independent check, with \mbox{$c_5^{(3)}=-46.88(2)$}, in good agreement with
\beq
c_5^{(3)}=-\frac{545}{108}\zeta_6-\frac{260}{9}\zeta_3^2=-46.876\ldots\,,
\label{eq:c53}
\eeq
obtained using~\eqref{eq:c4}, \eqref{eq:FF3} and~\eqref{eq:CA3}.

Comparing~\eqref{eq:2loop}, \eqref{eq:FF3} and~\eqref{eq:CA3} with our conjectures in Table~\ref{tab:weak} reveals perfect agreement for the BDS constants $C_A$ and $C_F$ through three loops.

\section{Four-loop predictions}\label{sec:four}
Beyond three loops, our conjectures become predictions. At four loops, known results for the four-gluon amplitude extend only through its $1/\epsilon$ pole~\cite{Bern:2006ew,Cachazo:2007ad,Dixon:2017nat}, while the five-gluon amplitude is only known at integrand level~\cite{Ambrosio:2013pba}. Hence, neither $c_4^{(4)}$ nor $c_5^{(4)}$ is available in the literature.

The Sudakov form factor, on the other hand, has been computed analytically~\cite{Lee:2021lkc}, giving
\begin{align}
S&=\zeta_2g^2-\Big(\frac{104}{9}\zeta_3^2+\frac{12352}{945}\zeta_2^3\Big)g^6\label{eq:Sudfin}\\
&\quad+\Big(\frac{24}{5}\zeta_{5,3}+184\zeta_3\zeta_5+41\zeta_2\zeta_3^2+\frac{1505381}{10500}\zeta_2^4\Big)g^8\,,\nonumber
\end{align}
where $\zeta_{5,3}=\sum_{m>n\ge1}m^{-5}n^{-3}$ is a depth-two multiple zeta value.

Inserting~\eqref{eq:Sudfin} in~\eqref{eq:Sud}, together with our conjecture for $C_F^{(4)}$ in Table~\ref{tab:weak}, we obtain the four-loop coefficient
\beq
f_2^{(4)}=-\frac{192}{5}\zeta_{5,3}-4032\zeta_3\zeta_5-520\zeta_2\zeta_3^2-\frac{828581}{180}\zeta_8\,,
\label{eq:f24}
\eeq
which completes the list of coefficients $f_k^{(4)}$ (see Appendix~\ref{app:ffunc} for a summary). The corresponding predictions for the four- and five-gluon amplitudes read
\begin{align}
c_4^{(4)}&=\frac{48}{5}\zeta_{5,3}+208\zeta_3\zeta_5+130\zeta_2\zeta_3^2-\frac{40819}{720}\zeta_8\nonumber\\
&=511.6867\ldots\,,\label{eq:c44}\\
c_5^{(4)}&=12\zeta_{5,3}+460\zeta_3\zeta_5+\frac{325}{2}\zeta_2\zeta_3^2+\frac{133061}{576}\zeta_8\nonumber\\
&=1192.0035\ldots\,,\label{eq:c54}
\end{align}
using~\eqref{eq:c4}.

After these predictions were obtained, we learned that the eight planar four-loop integrals of~\cite{Bern:2006ew,Bern:2010tq} have been evaluated analytically through their finite parts, using differential equations, and that the resulting constant agrees exactly with~\eqref{eq:c44}~\cite{Ruf:private}!

These two data points, the Sudakov form factor and the four-gluon amplitude, only fix two linear combinations of the three unknowns $C_A^{(4)}$, $C_F^{(4)}$ and $f_2^{(4)}$. In particular, eliminating $f_2^{(4)}$ from~\eqref{eq:c4} and~\eqref{eq:Sud}, they fully determine $C_A^{(4)}-2C_F^{(4)}$, in agreement with Table~\ref{tab:weak}. To verify our predictions~\eqref{eq:f24} and~\eqref{eq:c54}, one more data point would be needed, such as a direct computation of $c_5^{(4)}$.

\section{Strong coupling checks}
Further evidence for our conjectures can be found at strong coupling, $\lambda\to\infty$, using string theory. On this side of the AdS/CFT correspondence, the amplitude is more easily computed via its dual description as a null polygonal Wilson loop $W_n$. Alday and Maldacena showed that it exponentiates, with an exponent given, at leading order, by the area $A_n$ of the minimal surface in AdS$_5$ ending on the null polygon formed by the momenta~\cite{Alday:2007hr}
\beq
\ln W_n=-\frac{\sqrt\lambda}{2\pi}A_n+\dots\,.
\label{eq:AM}
\eeq
The area itself is divergent and requires a regulator. It is commonly computed with a radial cutoff~\cite{Alday:2009dv}. The area then splits into a divergent part, a BDS-like contribution and a (conformally invariant) regularized area,
\beq
A_n=A^{\rm div}_n+A^{\rm BDS\text{-}like}_n+A^{\rm reg}_n\,.
\label{eq:area}
\eeq
For $n=4,5$, $A^{\rm reg}_n$ is a pure number~\cite{Alday:2009dv,Alday:2010vh},
\beq
A^{\rm reg}_4=0\,,\qquad A^{\rm reg}_5=\frac{3\pi}{8}\,,
\label{eq:Areg45}
\eeq
whereas $A^{\rm BDS\text{-}like}_n=-\frac14\big[F^{(1)}_{A,n}-\phi_n\big]$ is, up to normalization, the one-loop finite part minus its constant. Explicitly~\cite{Bern:2005iz},
\begin{align}
F^{(1)}_{A,4}&=\ln^2{\left(\frac{s}{t}\right)}+\phi_4\,,\nonumber\\
F^{(1)}_{A,5}&=-\frac12\sum_{i=1}^5\ln{\left(\frac{s_{i,i+1}}{s_{i+1,i+2}}\right)}\ln{\left(\frac{s_{i-1,i}}{s_{i+2,i+3}}\right)}+\phi_5\,,
\label{eq:F45}
\end{align}
where $s=s_{12}$, $t=s_{23}$, $\phi_4=8\zeta_2$ and $\phi_5=\frac{15}{2}\zeta_2$.

The radial cutoff is different from dimensional regularization, but shares with it the property that divergences are localized at the cusps and factorize wedge by wedge. By scheme independence, the two should thus lead to the same $C_A$, and differ only by terms proportional to $n$. Taking this into account and comparing~\eqref{eq:AM} and~\eqref{eq:BDS}, we get, for $n=4,5$ (i.e.\ $R_{A,n}=0$),
\beq
C_A=-\frac{\sqrt\lambda}{2\pi}A^{\rm reg}_n-\frac{\Gc}{4}\,\phi_n-n\,c+\Delta_{n/4}\ln m\,,
\label{eq:Kn}
\eeq
with \mbox{$\Gc\simeq\sqrt\lambda/(2\pi)$}, to leading order at strong coupling. Here, $c$ is a constant per cusp, which accounts for the change of regulator. It is not known a priori, but it is independent of $n$. With two values of $n$, Eq.~\eqref{eq:Kn} can be solved for both $C_A$ and $c$.

The last term in~\eqref{eq:Kn} is the sphere contribution, which is not predicted by the minimal-area analysis~\cite{Basso:2014jfa}. It comes from the fluctuations of the string on $S^5$, which are classically massless and are described at low energies by the O(6) sigma model. The latter is asymptotically free and dynamically generates an exponentially small mass gap~\cite{Alday:2007mf,Fioravanti:2008rv,Basso:2008tx}
\beq
m=\frac{2^{1/4}}{\Gamma(5/4)}\,\lambda^{1/8}\,e^{-\sqrt\lambda/4}\,\big(1+O(1/\sqrt\lambda)\big)\,.
\label{eq:massgap}
\eeq
This term is enhanced to the same order as the classical area, since $\ln m\simeq-\sqrt\lambda/4$. It is obtained by mapping the Wilson loop to a branch-point twist field in the O(6) model~\cite{Basso:2014jfa,Cardy:2007mb}. Going around an $n$-gon takes $n$ mirror moves~\cite{Basso:2013vsa}, each corresponding to a Euclidean rotation by $\pi/2$. This gives a total angle $2\pi k$ with $k=n/4$, or a twist field for a conical excess $2\pi(k-1)$. It yields $\Delta_k\ln m$, with dimension
\beq
\Delta_k=\frac{5}{12}\Big(k-\frac1k\Big)\,,
\label{eq:Deltak}
\eeq
where $5$ is the central charge of the O(6) model.

The square ($n=4$) has no excess, $\Delta_1=0$, so the sphere term vanishes. The pentagon ($n=5$) has excess angle $\pi/2$ and $\Delta_{5/4}=\frac{3}{16}$, which shifts $C_{A}$ in~\eqref{eq:Kn} by $-\frac{3}{64}\sqrt\lambda$. Solving~\eqref{eq:Kn} for $n=4,5$ gives
\beq
C_A=\Big(\frac{15}{16}-\frac{5\pi}{24}\Big)\sqrt\lambda+O(\ln\lambda)\,.
\label{eq:CAstrong}
\eeq
On the other hand, the strong-coupling expansion of $D_\alpha$ is~\cite{Basso:2020xts,Bajnok:2024bqr}
\beq
D_\alpha=4\pi g\Big(\frac{1}{4}-\frac{\alpha^2}{\pi^2}\Big)-\Big(\frac{1}{4}+\frac{\alpha^2}{\pi^2}\Big)\ln{(4g)}+O(g^0)\,.
\label{eq:Dstrong}
\eeq
With $D_{\pi/4}\simeq\frac{3\pi}{4}g$ and $\Gc\simeq2g$, the conjecture~\eqref{eq:conjA} gives $C_A\simeq(\frac{15\pi}{4}-5\zeta_2)g$, which is exactly~\eqref{eq:CAstrong}!
\begin{table}[t]
\centering
\renewcommand{\arraystretch}{1.4}
\begin{tabular}{lccc}
\toprule
& $c/\sqrt\lambda$ & $C_A/\sqrt\lambda$ & $C_F/\sqrt\lambda$\\
\midrule
Area only & $-\tfrac{3}{16}+\tfrac{\pi}{96}$ & $\tfrac34-\tfrac{5\pi}{24}$ & $-\tfrac{\pi}{24}$\\
Area + O(6) & $-\tfrac{15}{64}+\tfrac{\pi}{96}$ & $\tfrac{15}{16}-\tfrac{5\pi}{24}$ & $\tfrac14-\tfrac{\pi}{24}$\\
\bottomrule
\end{tabular}
\caption{Leading strong-coupling values for the constants $c$, $C_A$ and $C_F$, from the minimal surfaces alone and including the O(6) twist fields of the pentagon and the zig-zag. The values of $C_A$ and $C_F$ in the last row agree with~\eqref{eq:conjA} and~\eqref{eq:conjF}.}
\label{tab:strong}
\end{table}

The same analysis applies to the Sudakov ($n=2$) form factor. At strong coupling it is described by a periodic zig-zag Wilson line~\cite{Alday:2007he}, whose regularized area per period is $A^{\rm reg}_F=3\pi/4$~\cite{Maldacena:2010kp}. The analogue of~\eqref{eq:Kn} is
\beq
C_F=-\frac{\sqrt\lambda}{2\pi}A^{\rm reg}_F-\frac{\Gc}{4}\,\phi_F-2c+\Delta_{1/2}\ln m\,,
\label{eq:KF}
\eeq
with $\phi_F=F^{(1)}_{F,2}=\zeta_2$, see~\eqref{eq:Sud}, and with the same constant $c$ as before. A period of the zig-zag has two edges, and two mirror moves bring us back to the starting edge~\cite{Sever:2020jjx}. The total angle is thus $\pi$, i.e.\ $k=\frac12$. This is a conical deficit, with negative dimension $\Delta_{1/2}=-\frac58$, which raises $C_F$ by $\frac{5}{32}\sqrt\lambda$. Using the value of $c$ in Table~\ref{tab:strong}, Eq.~\eqref{eq:KF} gives
\beq
C_F=\Big(\frac14-\frac{\pi}{24}\Big)\sqrt\lambda+O(\ln\lambda)\,,
\label{eq:CFstrong}
\eeq
in exact agreement with~\eqref{eq:conjF} and~\eqref{eq:Dstrong}. It is worth stressing that, for both amplitudes and form factors, the agreement with the conjectures relies on the O(6) sector (see Table~\ref{tab:strong}).

Corrections to~\eqref{eq:CAstrong} are harder to control. From~\eqref{eq:Dstrong}, the conjecture predicts a logarithmic term $-\frac{25}{16}\ln g$ in $C_{A}$. Such terms are not unusual for string partition functions. For example, the circular Maldacena--Wilson loop~\cite{Erickson:2000af}, $W_{\textrm{circle}}\simeq\sqrt{2/\pi}\,\lambda^{-3/4}e^{\sqrt\lambda}$, has a $\lambda$-dependent prefactor, whose worldsheet origin is rather subtle~\cite{Giombi:2020mhz}. In our case a test would require the normalization of the pentagon or zig-zag twist field, or of the string path integral in general, which is currently beyond reach.

\section{Finite coupling}
\begin{figure}[t]
\centering
\includegraphics[width=\columnwidth]{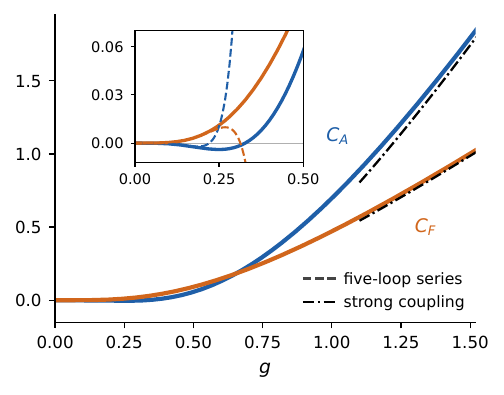}
\caption{The constants $C_A$ and $C_F$ as functions of the coupling $g=\sqrt\lambda/4\pi$, from the conjectures~\eqref{eq:conjA} and~\eqref{eq:conjF}. Solid lines show their numerical evaluation, compared at strong coupling with the leading $g$ and $\ln{g}$ terms from~\eqref{eq:Dstrong} (dash-dotted), with the constant term matched at $g=4$. The inset zooms in on the weak-coupling region and compares with the five-loop expansion of Table~\ref{tab:weak} (dashed).}
\label{fig:coupling}
\end{figure}

The conjectures can also be evaluated numerically at any coupling by truncating $\K$ to a finite matrix~\cite{Benna:2006nd}. Since its entries are suppressed at large indices, a truncation growing linearly with $g$ is enough. The result is shown in Fig.~\ref{fig:coupling}. Interestingly, $C_A$ is negative at weak coupling but changes sign near $g\approx0.33$, while $C_F$ is positive for all $g$. The five-loop series ceases to be reliable around $g\approx1/4$, the radius of convergence of the weak-coupling expansion~\cite{Beisert:2006ez,Basso:2020xts,Bajnok:2024bqr}, while the strong-coupling formulas describe the curves well for $g\gtrsim1$.

\section{Conclusion}
We have proposed exact expressions for the scheme-independent BDS constants of planar MHV amplitudes and form factors in terms of Fredholm determinants of the tilted BES kernel. They reproduce all available data at weak coupling and the leading strong-coupling behavior of both amplitudes and form factors, including the contribution of the O(6) sigma model.

From four loops on, our proposals are predictions. Combined with the four-loop Sudakov form factor, they determine the four-loop coefficient $f^{(4)}_{2}$, Eq.~\eqref{eq:f24}, as well as the finite parts of the logarithm of the four- and five-gluon amplitudes at four loops, Eqs.~\eqref{eq:c44} and~\eqref{eq:c54}, the former in agreement with an unpublished evaluation of the four-loop integrals~\cite{Ruf:private}. The higher-loop entries of Table~\ref{tab:weak} will do the same once any one of these observables, the Sudakov form factor or the $n=4$ or $5$ amplitude, is known to higher loops.

These predictions also have a striking property, namely, the BDS constants involve only products of single zeta values, and no multiple zeta values (MZVs). This is a known all-loop feature of the BES kernel, shared by other observables governed by it, such as~$\Gc$. It may still come as a surprise, since MZVs enter naturally in higher-loop calculations, starting with $\zeta_{5,3}$ at four loops. According to our conjectures, these should come entirely from the coefficients $f_2^{(L)}$. The four-loop data support this claim, as the $\zeta_{5,3}$ terms of~\eqref{eq:Sudfin} and~\eqref{eq:c44} are both accounted for by $f_2^{(4)}$ in~\eqref{eq:f24}. A four-loop computation of the $n=5$ amplitude, or of any other observable with the same coefficients $f_k^{(L)}$, would separate $C_A^{(4)}$ from $C_F^{(4)}$ and test this property for each constant individually.

At a more conceptual level, the factor of five in~\eqref{eq:conjA}, the role of the octagon in~\eqref{eq:conjF}, and the relation to the cosmic normalization of the six-gluon amplitude call for an explanation. A step in this direction is taken in Appendix~\ref{app:sudakov}. Dividing amplitudes by suitable products of Sudakov form factors, and subtracting a constant proportional to the number of legs in the logarithm of these ratios, leaves the constant $(5-n)\ln\rho$, which vanishes for $n=5$ and reduces to the cosmic normalization for $n=6$. The same subtraction points to a natural candidate for the normalization of the $n=3$ form factor,
\begin{align}
\ln\rho_F&=\ln\rho-\frac12\zeta_2\Gc+\frac12D_0\nonumber\\
&=-7\zeta_4\,g^4+\Big(\frac{331}{3}\zeta_6+8\zeta_3^2\Big)g^6+O(g^8)\,,
\label{eq:rhoF}
\end{align}
which agrees with the cosmic normalization introduced in~\cite{Dixon:2021tdw} up to the octagon determinant~$D_0$. Recent explorations of the form factor at higher loops provide independent evidence for this combination~\cite{Dixon:inprep}.

Our proposals should apply to any regularization in which divergences factorize wedge by wedge. Other interesting schemes exist where this is not the case. An example is the Coulomb branch with masses on the external legs~\cite{Caron-Huot:2021usw,Belitsky:2022itf}. In the massless limit, the divergent part of $\ln\mathcal A_n$ is a quadratic form in the logarithms $l_i=\ln p_i^2$ of the masses, whose Fourier modes are governed by the tilted cusp anomalous dimensions $\Gamma_\alpha$~\cite{Basso:2026vmx,Bercini:2024pya,Bargheer:2025ybg,Belitsky:2026ukb}. At $L$ loops it couples legs separated by up to $L$ steps, not only adjacent ones. In this case, the constant part of $\ln\mathcal A_n$ should contain a more intricate scheme-dependent component, which makes the extraction of $C_A$ harder.

The connection with Coulomb-branch amplitudes is nevertheless worth exploring. These amplitudes are related to large-charge correlators~\cite{Caron-Huot:2021usw,Bargheer:2025ybg}, which can be computed by hexagonalization~\cite{Basso:2015zoa,Fleury:2016ykk,Eden:2016xvg}, and determinants of the type considered here also appear naturally for them, starting with the octagon~\cite{Coronado:2018cxj,Kostov:2019stn,Belitsky:2019fan}. This suggests a route to an integrability-based derivation of our conjectures, which are not directly accessible through the pentagon and form factor OPEs. It is also intriguing that the very same determinants, $D_{\pi/4}$ and $D_0$, enter the structure constants of twist-two operators at large spin~\cite{Georgoudis:2026flq}.

Finally, through the principle of maximal transcendentality~\cite{Kotikov:2002ab,Kotikov:2004er}, our formulas should also have applications to perturbative computations in QCD. In particular, this principle is expected to relate $\mathcal N=4$ form factors to the maximally transcendental part of quark and gluon form factors in QCD~\cite{Gehrmann:2011xn}, and it would be interesting to see if our conjecture for $C_F$ can help push their calculation to higher loops.

\begin{acknowledgments}
I would like to thank Lance Dixon for inspiring discussions and suggestions, and Michael Ruf for sharing unpublished results on the four-loop four-gluon amplitude. I am grateful to Lance Dixon and Matthias Wilhelm for informing me that, in their own work on the $n=3$ form factor at high loop orders, they have arrived at the same normalization $\rho_F$~\cite{Dixon:inprep}. Parts of this work were carried out with the assistance of Claude (Opus~5.5, Anthropic), which was used for literature searches, computer-algebra checks, numerical evaluations, and preparing the manuscript. All results were verified by the author, who takes full responsibility for the content.
\end{acknowledgments}

\appendix
\section{Wedge form and infrared coefficients}\label{app:ffunc}
\emph{Wedge form.} Expanding the poles in~\eqref{eq:BDS}, the $O(\epsilon^0)$ term of $\ln\mathcal A_n$ takes the form
\beq
\ln\mathcal A_n\big|_{\epsilon^0}\stackrel{\rm BDS}{=}-\frac14\sum_{i=1}^nw_i+\frac{\Gc}{4}F^{(1)}_{A,n}+C_A\,,
\label{eq:wedge}
\eeq
with the same $F^{(1)}_{A,n}$ and $C_A$, and with wedge factors
\beq
w_i=\frac{\Gc}{2}\,\ell_i^2+\Gamma_{\rm coll}\,\ell_i+\tilde C\,,\quad \ell_i=\ln{\left(\frac{\mu^2}{-s_{i,i+1}}\right)}\,.
\label{eq:wi}
\eeq
This form, closer to that found for the Higgs regulator~\cite{Alday:2009zm,Henn:2010bk}, makes the wedge factorization manifest. It trades the coefficients $f_k^{(L)}$ for the cusp and collinear anomalous dimensions
\beq
\Gc=4\sum_{L\ge1}g^{2L}f_0^{(L)}\,,\quad \Gamma_{\rm coll}=4\sum_{L\ge2}g^{2L}\frac{f_1^{(L)}}{L}\,,
\label{eq:GcGcoll}
\eeq
and a constant per wedge,
\beq
\tilde C=4\sum_{L\ge2}g^{2L}\frac{f_2^{(L)}}{L^2}\,.
\label{eq:Ctilde}
\eeq
Note that $c_n=C_A-\frac n4\tilde C$ in~\eqref{eq:c4}. For $n\ge6$, $R_{A,n}$ must be added to the right-hand side of~\eqref{eq:wedge}.

\emph{Coefficients.} In our normalization, with $f^{(1)}=1$, the coefficients in dimensional regularization read
\begin{align}
f^{(2)}&=-2\zeta_2-2\zeta_3\,\epsilon-2\zeta_4\,\epsilon^2\,,\label{eq:f4}\\
f^{(3)}&=22\zeta_4+\big(24\zeta_5+20\zeta_2\zeta_3\big)\epsilon+\Big(124\zeta_3^2+\frac{1909}{12}\zeta_6\Big)\epsilon^2\,,\nonumber\\
f^{(4)}&=-\big(219\zeta_6+8\zeta_3^2\big)\nonumber\\
&\quad-\big(300\zeta_7+256\zeta_2\zeta_5+384\zeta_4\zeta_3\big)\epsilon\nonumber\\
&\quad-\Big(\frac{192}{5}\zeta_{5,3}+4032\zeta_3\zeta_5+520\zeta_2\zeta_3^2+\frac{828581}{180}\zeta_8\Big)\epsilon^2\,.\nonumber
\end{align}
Equivalently, using~\eqref{eq:GcGcoll} and~\eqref{eq:Ctilde},
\begin{align}
&\Gc=4g^2-8\zeta_2g^4+88\zeta_4g^6-(876\zeta_6+32\zeta_3^2)g^8+\dots\,,\nonumber\\
&\Gamma_{\rm coll}=-4\zeta_3g^4+\Big(32\zeta_5+\frac{80}{3}\zeta_2\zeta_3\Big)g^6\nonumber\\
&\enspace-\big(300\zeta_7+256\zeta_2\zeta_5+384\zeta_4\zeta_3\big)g^8+\dots\,,\nonumber\\
&\tilde C=-2\zeta_4g^4+\Big(\frac{496}{9}\zeta_3^2+\frac{1909}{27}\zeta_6\Big)g^6\nonumber\\
&\enspace-\Big(\frac{48}{5}\zeta_{5,3}+1008\zeta_3\zeta_5+130\zeta_2\zeta_3^2+\frac{828581}{720}\zeta_8\Big)g^8+\dots\,.
\end{align}
The coefficients $f_2^{(2)}$ and $f_2^{(3)}$ are due to~\cite{Anastasiou:2003kj} and~\cite{Guan:2023gsz}, respectively, whereas $f_2^{(4)}$ was extracted from~\eqref{eq:Sudfin} and the conjecture~\eqref{eq:conjF} for $C_F$. The cusp and collinear anomalous dimensions follow from~\cite{Anastasiou:2003kj,Bern:2005iz,Beisert:2006ez,Bern:2006ew,Cachazo:2007ad,Dixon:2017nat,Agarwal:2021zft,Lee:2021lkc}.

\section{Higher loops}\label{app:higher}
The conjectures~\eqref{eq:conjA} and~\eqref{eq:conjF} give at six and seven loops
\begin{align*}
\frac{C^{(6)}_A}{2^6}&=-\frac{1020301865}{265344}\zeta_{12}+\frac{125}{4}\zeta_6\zeta_3^2+35\zeta_4\zeta_3\zeta_5\\
&\quad-\frac52\zeta_3^4-1470\zeta_3\zeta_9-\frac{3255}{2}\zeta_5\zeta_7\,,\\
\frac{C^{(7)}_A}{2^7}&=\frac{1775475}{64}\zeta_{14}-175\zeta_8\zeta_3^2-\frac{425}{2}\zeta_6\zeta_3\zeta_5\\
&\quad-\frac{525}{4}\zeta_4\zeta_3\zeta_7-\frac{285}{4}\zeta_4\zeta_5^2+50\zeta_3^3\zeta_5\\
&\quad+\frac{17325}{2}\zeta_3\zeta_{11}+9660\zeta_5\zeta_9+\frac{19725}{4}\zeta_7^2\,,\\
\frac{C^{(6)}_F}{2^6}&=\frac{27805029}{11056}\zeta_{12}-\frac{17}{2}\zeta_6\zeta_3^2-36\zeta_4\zeta_3\zeta_5\\
&\quad-\frac{105}{2}\zeta_2\zeta_3\zeta_7-\frac{51}{2}\zeta_2\zeta_5^2-\zeta_3^4\\
&\quad-588\zeta_3\zeta_9-651\zeta_5\zeta_7\,,\\
\frac{C^{(7)}_F}{2^7}&=-\frac{15931683}{896}\zeta_{14}+\frac{335}{12}\zeta_8\zeta_3^2+\frac{521}{4}\zeta_6\zeta_3\zeta_5\\
&\quad+210\zeta_4\zeta_3\zeta_7+99\zeta_4\zeta_5^2+\zeta_2\zeta_3^4\\
&\quad+294\zeta_2\zeta_3\zeta_9+273\zeta_2\zeta_5\zeta_7+20\zeta_3^3\zeta_5\\
&\quad+3465\zeta_3\zeta_{11}+3864\zeta_5\zeta_9+\frac{3945}{2}\zeta_7^2\,.
\end{align*}

\section{Sudakov-subtracted amplitudes and form factors}\label{app:sudakov}
The Sudakov form factor $\mathcal F_2(q^2)$ corresponds to two wedges of the form~\eqref{eq:wedge}, and the $O(\epsilon^0)$ term of its logarithm reads
\beq
\ln\mathcal F_2(q^2)\big|_{\epsilon^0}=-\frac12\,w(q^2)+\frac{\zeta_2}{4}\,\Gc+C_F\,,
\label{eq:F2wedge}
\eeq
where $w(q^2)$ is the wedge factor~\eqref{eq:wi} with $s_{i,i+1}\to q^2$, and $\zeta_2=F^{(1)}_{F,2}$. At $q^2=-\mu^2$, it reduces to~\eqref{eq:Sud}. The wedge factors in~\eqref{eq:wedge} can thus be removed by dividing the amplitude by a suitable product of Sudakov form factors~\cite{Henn:2011by}. Specifically, we consider
\beq
\ln\bA_n\equiv\ln\mathcal A_n-\frac12\sum_{i=1}^n\ln\mathcal F_2(s_{i,i+1})-\frac n4\,D_0\,.
\label{eq:Asub}
\eeq
In this combination, the poles in $\epsilon$ cancel, alongside the wedge factors and their scheme-dependent constant $\tilde C$. What is left of the constant is $C_A-\frac n2C_F-\frac n4D_0$, up to $\zeta_2$ terms. (Similarly, in~\cite{Henn:2011by}, the subtraction left the scheme-independent constants $C=C_A$ and $D=-\frac12C_F$.) Any other constant proportional to the number of legs could be subtracted as well. The choice $\frac n4D_0$ in~\eqref{eq:Asub} is the one that connects most directly with the cosmic normalization, as we now explain.

\emph{Amplitudes.} For $n\ge5$ not a multiple of four, the finite part $F^{(1)}_{A,n}$ in~\eqref{eq:A1poles} can be written as
\beq
F^{(1)}_{A,n}=B_n+\cE^{(1)}_n+\frac{3n}{2}\,\zeta_2\,.
\label{eq:A1fin}
\eeq
Here $B_n$ is the BDS-like ansatz~\cite{Alday:2009dv}. It takes care of the dual conformal anomaly and is the unique constant-free quadratic polynomial in $\ln{(-s_{i,i+1})}$ solving the anomalous dual conformal Ward identity. In the normalization of Eq.~\eqref{eq:area}, $B_n=-4A^{\rm BDS\text{-}like}_n$, and for $n=6$ (see also~\eqref{eq:F45} for $n=5$)
\beq
B_6=\frac12\sum_{i=1}^6\big(\ell_i^2-2\ell_i\ell_{i+1}+\ell_i\ell_{i+3}\big)\,, \label{eq:cE6}
\eeq
with $\ell_i$ as in~\eqref{eq:wi}. The $\zeta_2$-term follows directly from Eqs.~(4.57)--(4.58) of~\cite{Bern:2005iz}. The rest is a dual conformally invariant function $\cE^{(1)}_n$, known as the one-loop BDS-like normalized amplitude. In particular,
\beq
\cE^{(1)}_5=0\,,\qquad \cE^{(1)}_6=\sum_{i=1}^3{\rm Li}_2\Big(1-\frac1{u_i}\Big)\,,
\eeq
where $\cE^{(1)}_6$ is the function of~\cite{Caron-Huot:2016owq,Caron-Huot:2019vjl}, with $u_1=s_{12}s_{45}/(s_{123}s_{345})$, and cyclic, and $s_{i,i+1,i+2}=(p_i+p_{i+1}+p_{i+2})^2$ the three-particle Mandelstam invariants. In~\eqref{eq:Asub}, the $\zeta_2$-terms from~\eqref{eq:F2wedge} and~\eqref{eq:A1fin} add up to $\frac n4\zeta_2\Gc$, and with $\rho$ as in~\eqref{eq:CArho} the conjectures give
\beq
C_A-\frac n2C_F=(5-n)\ln\rho+\frac n4\big(D_0-\zeta_2\Gc\big)\,,
\eeq
so that both $\zeta_2\Gc$ and $D_0$ cancel in~\eqref{eq:Asub}, and
\begin{align}
\ln\bA_n&=\frac{\Gc}{4}\,B_n+\ln\cE_n+(5-n)\ln\rho\,,\label{eq:Asubres}\\
\cE_n&=\exp\Big[\frac{\Gc}{4}\,\cE^{(1)}_n+R_{A,n}\Big]\,.\nonumber
\end{align}
What remains is the BDS-like ansatz $B_n$, the BDS-like normalized amplitude $\cE_n$ and the constant $(5-n)\ln\rho$. For the pentagon, $\cE_5=1$ and the subtracted amplitude has no constant at all. For the hexagon,
\beq
\ln\bA_6=\frac{\Gc}{4}\,B_6+\ln{\left(\frac{\cE_6}{\rho}\right)}\,,
\eeq
which is the logarithm of the cosmically normalized amplitude~\cite{Caron-Huot:2019vjl,Basso:2020xts,Dixon:2023kop,Dixon:2026sjg}, up to the BDS-like ansatz~\eqref{eq:cE6}. In this form, the factor of five in~\eqref{eq:conjA} is the value of $n$ for which the constant vanishes, and the cosmic normalization of the hexagon is what remains at $n=6$. The square is different. Its one-loop constant is $8\zeta_2$ instead of $6\zeta_2$, and~\eqref{eq:Asub} gives
\beq
\ln\bA_4=\frac{\Gc}{4}\,\ln^2{\left(\frac{s}{t}\right)}+D_{\pi/4}\,,
\eeq
with $s=s_{12}$ and $t=s_{23}$.

\emph{Form factors.} The same subtraction applies to form factors. Focusing on $n=3$, we define
\beq
\ln\bF_3\equiv\ln\mathcal F_3-\frac12\sum_{i=1}^3\ln\mathcal F_2(s_{i,i+1})-\frac34\,D_0\,.
\label{eq:Fsub}
\eeq
The one-loop form factor takes the form~\eqref{eq:A1poles} with $n=3$, and with finite part~\cite{Dixon:2020bbt}
\beq
F^{(1)}_{F,3}=B_3+\cE^{(1)}_F+\frac92\,\zeta_2\,.
\eeq
Here,
\begin{align}
B_3&=\sum_{i=1}^3\big(\ell_i^2-\ell_i\ell_{i+1}\big)=\frac12\sum_{i=1}^3\ln^2{\left(\frac{u_i}{u_{i+1}}\right)}\,,\nonumber\\
\cE^{(1)}_F&=2\sum_{i=1}^3{\rm Li}_2\Big(1-\frac1{u_i}\Big)\,,
\end{align}
where $u_i=s_{i,i+1}/q^2$ and $q^2 = (p_1+p_2+p_3)^2$. With our conjecture for $C_F$ we find
\begin{align}
\ln\bF_3&=\frac{\Gc}{4}\,B_3+\ln\cE_F-\ln\rho_F\,,\label{eq:Fsubres}\\
\cE_F&=\exp\Big[\frac{\Gc}{4}\,\cE^{(1)}_F+R_{F,3}\Big]\,,\nonumber
\end{align}
with $\ln{\rho_F}$ as in~\eqref{eq:rhoF}. This is very close to the normalization introduced by Dixon, G\"urdo\u{g}an, McLeod and Wilhelm (DGMW)~\cite{Dixon:2021tdw}
\beq
\rho^{\rm DGMW}_F=\rho\,e^{-\zeta_2\Gc/2}\,.
\eeq
The two differ only by the octagon factor,
\beq
\rho_F=\rho^{\rm DGMW}_F\,e^{D_0/2}=\rho^{\rm DGMW}_F\left[\frac{\sinh(4\pi g)}{4\pi g}\right]^{1/8}\,.
\eeq
Since $D_0$ has an expansion in even zeta values only, its presence does not clash with the properties of the cosmic normalization, which concern the odd zeta values and the MZVs appearing in $\cE_F$ at special kinematic points~\cite{Dixon:2020bbt,Dixon:2021tdw}. Note also that $\ln\rho_F$, like $\ln\rho$, starts at two loops, see Eq.~\eqref{eq:rhoF}, whereas $\ln\rho^{\rm DGMW}_F=-2\zeta_2g^2+\dots$ starts at one loop. This makes $\rho_F$ a natural candidate for the normalization of the $n=3$ form factor. The arguments given here remain, however, suggestive, and call for a more detailed study at higher loops~\cite{Dixon:inprep}.


\bibliography{biblio}

\end{document}